\documentclass[preprint,aps]{revtex4}
\usepackage{graphicx}
\newcommand{\be}{\begin{equation}}
\newcommand{\ee}{\end{equation}}
\newcommand{\ba}{\begin{eqnarray}}
\newcommand{\ea}{\end{eqnarray}}

\newcommand{\f}{\frac}

\begin{document}
\title
{Hidden-Variable Theory: Subtlety and Diversity Inherent in the Quantum Realm
 \vspace{0.0cm}}
\author{Jeong Ryeol Choi\footnote{E-mail: choiardor@hanmail.net } \vspace{0.0cm}}

\affiliation{School of Electronic Engineering, Kyonggi University, 
Yeongtong-gu, Suwon,
Gyeonggi-do 16227, Republic of Korea \vspace{0.5cm}}

\begin{abstract}
\indent
We investigate a hidden-variable framework for quantum systems based on a pair of time-dependent 
variables: an amplitude and a phase. Different choices of these variables can reproduce the same 
classical trajectory, making their distinct time evolutions indistinguishable at the classical level. 
However, they can lead to different behavior from a quantum perspective, revealing distinctions that 
cannot be captured by classical mechanics. We develop this framework for three basic systems: 
the simple harmonic oscillator, the free particle, and the inverted oscillator. 
The hidden amplitude and phase jointly govern the 
evolution of the wave packets, leading to different quantum-state evolutions for each hidden-variable 
representation while preserving the same classical motion.
In particular, the hidden phase plays a distinctive role in quantum 
interference, giving rise to nonclassical behavior. 
This hidden-variable perspective provides new insight into the relationship between classical 
trajectories and quantum-state evolution, revealing how quantum diversity can emerge from 
classically equivalent descriptions.
\vspace{0.0cm} \\
\\
{\bf Keywords}: hidden variables, quantum states, probability density,
wave function, equation of motion
\end{abstract}

\maketitle

\ \ \  \\
{\bf 1. Introduction \vspace{0.2cm}}
\\
Since the early development of quantum mechanics, the question of whether its probabilistic 
description provides a complete account of physical reality has been a subject of considerable 
debate \cite{epr,diq1,bell,diq3,diq4,diq5}. Einstein and his collaborators questioned the completeness of quantum mechanics and 
suggested that additional variables, commonly referred to as hidden variables, might provide 
a more fundamental description of physical systems \cite{epr}. 
In this view, the apparently probabilistic outcomes of quantum measurements could arise from an 
underlying physical description involving variables that are not explicitly included in conventional 
quantum mechanics. However, Bell's theorem \cite{bell} and subsequent experimental tests by Clauser \cite{cla1}, 
Aspect \cite{aas3,aas4}, and Zeilinger \cite{zei2} demonstrated that local hidden-variable theories (HVTs) 
satisfying Bell inequalities cannot reproduce all the predictions of quantum mechanics. 
These results, while placing fundamental constraints on possible HVTs, do 
not exclude every conceivable hidden-variable framework \cite{bmi1,bmi2}. 
Rather, they motivate a more careful 
examination of the assumptions underlying such theories and the possible roles of additional 
variables in quantum descriptions, requiring deeper understanding.

Quantum mechanics has achieved remarkable success in describing physical phenomena, including 
many effects that have no direct classical counterparts. Nevertheless, the relationship between 
classical and quantum descriptions remains an important issue in fundamental physics. 
In particular, a classical trajectory does not generally provide a complete description of 
the corresponding quantum state, whose evolution involves both probability amplitudes and 
phases \cite{wra}. 
This raises an interesting question: could there be additional variables that remain 
indistinguishable at the classical level but play a role in determining the quantum-state 
description? Investigating this possibility may provide a complementary perspective on the 
relationship between classical mechanics and quantum mechanics.

In this work, we explore this question by introducing a pair of time-dependent variables, 
an amplitude and a phase, as hidden variables in the description of quantum systems. 
The central idea is to construct these variables in such a way that their combined evolution 
reproduces the prescribed classical equation of motion, while their individual time dependences 
can differ without changing the resulting classical trajectory. We then investigate how these 
different hidden-variable representations are reflected in the corresponding quantum states. 

We first develop this framework for the harmonic oscillator, which provides a convenient 
setting for examining the relationship between the hidden variables and quantum-state evolution. 
We then extend the formalism to a free particle and an inverted oscillator to investigate its 
applicability to systems with different types of classical dynamics. These examples demonstrate 
that different choices of hidden variables can reproduce identical classical trajectories 
while giving rise to different quantum descriptions. In this way, we examine how the 
hidden-variable structure provides information about quantum-state evolution that is not apparent 
from the corresponding classical motion.
Through this approach, we aim to provide a theoretical framework for exploring the role of 
time-dependent amplitude and phase variables in connecting classical trajectories with 
quantum-state evolution.
\\
\\
{\bf 2. Conditions for Hidden Variables \vspace{0.2cm}} \\
Before proceeding, it is useful to clarify what is meant by hidden variables. We therefore introduce 
criteria for identifying hidden variables in classical and quantum mechanics. \\
i) {\it Criteria from classical mechanics}:
Suppose that a classical solution $q(t)$, namely, a
solution of Newton’s equation of motion,
can be represented in terms of a set of time-dependent variables 
$\eta_1$, $\eta_2$, $\eta_3$, $\cdots$, and $\eta_l$.
Then, it can be expressed as
\be
q = q (\eta_1, \eta_2, \eta_3, \cdots, \eta_l). \label{c1}
\ee
Here, all variables are understood to be functions of time $t$, but their explicit 
time dependence is suppressed for convenience. 
To examine the possibility of non-unique variable representations of the same classical trajectory, 
we consider several sets of time-dependent variables:
\ba
q_1 &=& q_1 (\eta_1^{(1)}, \eta_2^{(1)}, \eta_3^{(1)}, \cdots, \eta_l^{(1)}), \nonumber \\
q_2 &=& q_2 (\eta_1^{(2)}, \eta_2^{(2)}, \eta_3^{(2)}, \cdots, \eta_l^{(2)}),  \label{c2} \\
q_3 &=& q_3 (\eta_1^{(3)}, \eta_2^{(3)}, \eta_3^{(3)}, \cdots, \eta_l^{(3)}), \nonumber \\
& &~~~\cdots\cdots\cdots. \nonumber
\ea
Suppose that these solutions yield the same classical trajectory:
\be
q_1 = q_2 = q_3 = \cdots, \label{c3}
\ee
even though their corresponding variable sets are distinct, as expressed by
\be
\eta_i^{(j)} \neq \eta_i^{(j')} ~~~~~~~(j \neq j', ~i=1,2,3,\cdots,l). \label{c4}
\ee
Then, the classical dynamics remains unaffected by the choice among these different sets of variables.
For this to be possible, the members of the variable sets
($\eta_1^{(j)}, \eta_2^{(j)}, \eta_3^{(j)}, \cdots, \eta_l^{(j)}$), where $j=1,2,3,\cdots$, must satisfy 
certain relationships with one another. \\
ii) {\it Criteria from quantum mechanics}:
In contrast, the quantum solutions (i.e., solutions of the Schrödinger equation) corresponding to 
$q_1$, $q_2$, $q_3$, $\cdots$ are different from one another, even though the corresponding classical 
solutions are identical.

To examine this possibility, let us consider the following wave functions:
\ba
\psi_1 &=& \psi_1 (\eta_1^{(1)}, \eta_2^{(1)}, \eta_3^{(1)}, \cdots, \eta_l^{(1)}), \nonumber \\
\psi_2 &=& \psi_2 (\eta_1^{(2)}, \eta_2^{(2)}, \eta_3^{(2)}, \cdots, \eta_l^{(2)}),  \label{c5} \\
\psi_3 &=& \psi_3 (\eta_1^{(3)}, \eta_2^{(3)}, \eta_3^{(3)}, \cdots, \eta_l^{(3)}), \nonumber \\
& &~~~\cdots\cdots\cdots. \nonumber
\ea
Here, $\psi_j$ denotes the quantum solution (wave function) corresponding to the classical solution $q_j$.
Each $\psi_j$ is, in general, a function of position $q$ and time $t$, but these arguments are 
omitted for brevity.

We then consider the condition
\be
\psi_j \neq \psi_{j'} ~~~~~~~(j \neq j'). \label{c6}
\ee
Thus, although $q_1$, $q_2$, $q_3$, $\cdots$ represent the same classical solution, their corresponding 
quantum solutions are different from one another. \\
iii) {\it Conclusion}:
Under the above conditions, the variables $\eta_1$, $\eta_2$, $\eta_3$, $\cdots$, and $\eta_l$ can be 
regarded as hidden variables from the perspective of quantum mechanics.
However, whether such variables exist for actual mechanical systems, and if they do, how many kinds 
there are and what forms they take, are separate issues.
Whether they yield deterministic
results or not is also another question.
Therefore, the present criteria provide a general framework for identifying variables that may be 
hidden from the perspective of quantum mechanics, without necessarily requiring deterministic 
quantum-mechanical outcomes, such as those associated with local HVTs 
challenged by the experiments discussed in Refs. \cite{cla1,aas3,aas4,zei2}.
Our purpose is simply to explore the underlying nature of physical reality as it is, rather than to 
reconstruct it through artificial assumptions or manipulations.
\\
\\
{\bf 3. Hidden-Variable Theory \vspace{0.2cm}} \\
{\bf 3.1. Inspiration from observation of harmonic-oscillator mechanics} \\
{\it 3.1.1. Central idea in setting hidden variables } \\
The observation of the dynamical behavior of the simple harmonic oscillator (SHO) 
provides the basic motivation for formulating our HVT.
The classical solution of the SHO can be expressed in terms of 
an amplitude and a phase.
In its standard representation, the amplitude remains constant in time, while the phase evolves 
linearly with time, resulting in a sinusoidal oscillation.

However, what happens if we allow the amplitude to vary with time? In that case, the phase evolution 
may also take a different form, while their combined contribution continues to reproduce the 
same classical trajectory.
Consequently, there may exist multiple pairs of time-dependent amplitudes and phases, each exhibiting 
a different time evolution but yielding an identical classical solution.

We propose that such time-dependent amplitudes and phases may be regarded as two interdependent 
hidden variables.
By examining this possibility, we develop a hidden-variable interpretation of the 
corresponding quantum dynamics of the SHO.
This is the central hypothesis underlying our formulation of a hidden-variable-based mechanical theory.
\\
{\it 3.1.2. Formulation of hidden variables from a classical perspective} \\
Our approach is based on utilizing the general expression of the classical solutions for the SHO.
To begin with, we consider its classical equation of motion, which is
\be
\ddot{q} + \omega^2 q =0, \label{1}
\ee
where $\omega$ is the angular frequency.
As is well known, the standard solution of this equation, denoted by $q_{{\rm cl},0}$, is
\be
q_{{\rm cl},0} = A_0 \cos (\omega t + \theta), \label{2}
\ee
where $A_0$ is a constant amplitude and $\cos (\omega t + \theta)$ is a sinusoidally evolving phase factor.

Now let us suppose that the amplitude of Eq. (\ref{2}) is dependent on time. 
What would this imply?
Our theory of hidden variables starts from this question.
Such a time-dependent parametrization is not excluded {\it a priori}, 
provided that the resulting functions satisfy the original equation of motion.
With this in mind, let us consider the following solution of Eq. (\ref{1}):
\be
q_{\rm cl} = A(t) \times \Phi(t), \label{3}
\ee
where $A(t)$ is the amplitude that varies in time and $\Phi(t)$ is a conjugate
time-dependent phase factor.

To facilitate the mathematical formulation, we express the phase factor in a deformed sinusoidal form:
\be
\Phi(t) = \cos [\phi (t) + \theta], \label{4}
\ee
where $\phi (t)$ is a time-dependent function.
In this case, we may regard $A(t)$ and $\phi(t)$ (or $A(t)$ and $\Phi(t)$)
as a pair of conjugate hidden variables that characterize the same classical trajectory.

If we insert Eq. (\ref{3}) with Eq. (\ref{4}) into Eq. (\ref{1}), we have
\be
[\ddot{A}+ (\omega^2-\dot{\phi}^2)A]\cos(\phi  + \theta)-(2\dot{A}\dot{\phi} + A\ddot{\phi})\sin(\phi  
+ \theta) =0. \label{5'd}
\ee
Dividing both sides by $\Phi(t)$, we obtain the more compact expression
\be
\ddot{A} - 2\dot{\phi}\tan(\phi  + \theta)\dot{A} + [\omega^2 -\dot{\phi}^2-\tan(\phi
+ \theta)\ddot{\phi}]A =0, \label{5}
\ee
which is valid when $\Phi(t) \neq 0$. 
Hence, the functional forms of $A(t)$ and $\phi(t)$ are interrelated through this equation. 
Once one of them is specified, the other must satisfy the equation accordingly, subject 
to appropriate initial and regularity conditions.
When $\Phi(t)=0$, Eq. (\ref{5'd}) must be used instead of Eq. (\ref{5}), 
and this convention applies throughout the subsequent analysis.
Since the trajectory of the classical oscillator still follows Eq. (\ref{1}) under the 
constraint of Eq. (\ref{5}), different hidden-variable configurations cannot be distinguished 
by observing the oscillatory motion within the framework of classical mechanics.
However, their differences may become distinguishable through quantum-mechanical 
observations.
Furthermore, Eq. (\ref{4}) implies $-1 \leq \Phi(t) \leq 1$, 
and hence the relation 
$|A(t)| \geq |q_{\rm cl}(t)|$ must hold at every moment.
In the next subsection, we will analytically examine the underlying physical mechanism from a 
quantum-mechanical perspective using a specific example. 
This analysis will allow us to examine the consistency of our theory and provide further 
insight into the underlying mechanism of hidden-variable-based mechanics.
\\
{\it 3.1.3. Quantum perspective on hidden variables and their effects 
} \\
We explore the quantum-mechanical aspects associated with hidden variables and examine how 
they affect quantum-mechanical results.
For convenience, we write the amplitude of the oscillator in the form
\be
A(t)={Q}_0 \sqrt{f(t)}, \label{6} \\
\ee
where $Q_0$ is a constant.
As a particular example that allows an analytical treatment, we choose 
\be
f(t) = f_0[1-\kappa \cos(2\omega t+\vartheta)], \label{6+1}
\ee
where $\kappa = (1-1/f_0^2)^{1/2}$
whereas $f_0$ is a real constant satisfying $f_0 \geq 1$.
Then, $\phi(t)$ is obtained by inserting Eq. (\ref{6}) into Eq. (\ref{5})
as $\phi(t)=\omega T(t)$, where
\be
T(t) = \int^t \f{1}{f(t')} d t' . \label{7}
\ee
More explicitly, evaluating the integral gives
\be
\phi(t) = {\rm tan}^{-1} [f_0 (1+\kappa) \tan(\omega t +\vartheta/2)] + \Theta(t) + \phi_0, \label{8} \\
\ee
where $\phi_0$ is an integral constant and
\be
\Theta(t)=\pi \sum_{l=0}^{\infty} {\textsf u}[t-(2l+1)\pi/(2\omega)+\vartheta/(2\omega)],
 \label{10}
\ee
with ${\textsf u}$ denoting the Heaviside step function.
Because Eq. (\ref{3}) with Eqs. (\ref{4}) and (\ref{6})  
is actually the same as Eq. (\ref{2})
from the perspective of classical mechanics, the value of $Q_0$ is determined by
\be
Q_0 = \f{\cos(\omega t +\theta)}{\sqrt{f(t)}\cos[\phi(t)+\theta]} A_0~(={\rm const.}). \label{11}
\ee

We now turn to the quantum-mechanical description.
Most fundamental quantum systems, including the harmonic oscillator, can be described using
ladder operators, namely, annihilation and creation operators.
For the system that we treat here, we consider the annihilation operator of the form
$
\hat{a}= \sqrt{{\zeta}/{2}}\left(1- i X \right) \hat{q}
+ [{i}/({\hbar}\sqrt{2\zeta})] \hat{p},  \label{12}
$
where
$\zeta = {m\omega}/[\hbar f(t)]$ and $X = {\dot{f}(t)}/({2\omega})$.
The annihilation operator and its Hermitian conjugate satisfy the canonical commutation relation
$[\hat{a}, \hat{a}^\dagger]=1$.

\begin{figure}
\centering
\includegraphics[keepaspectratio=true]{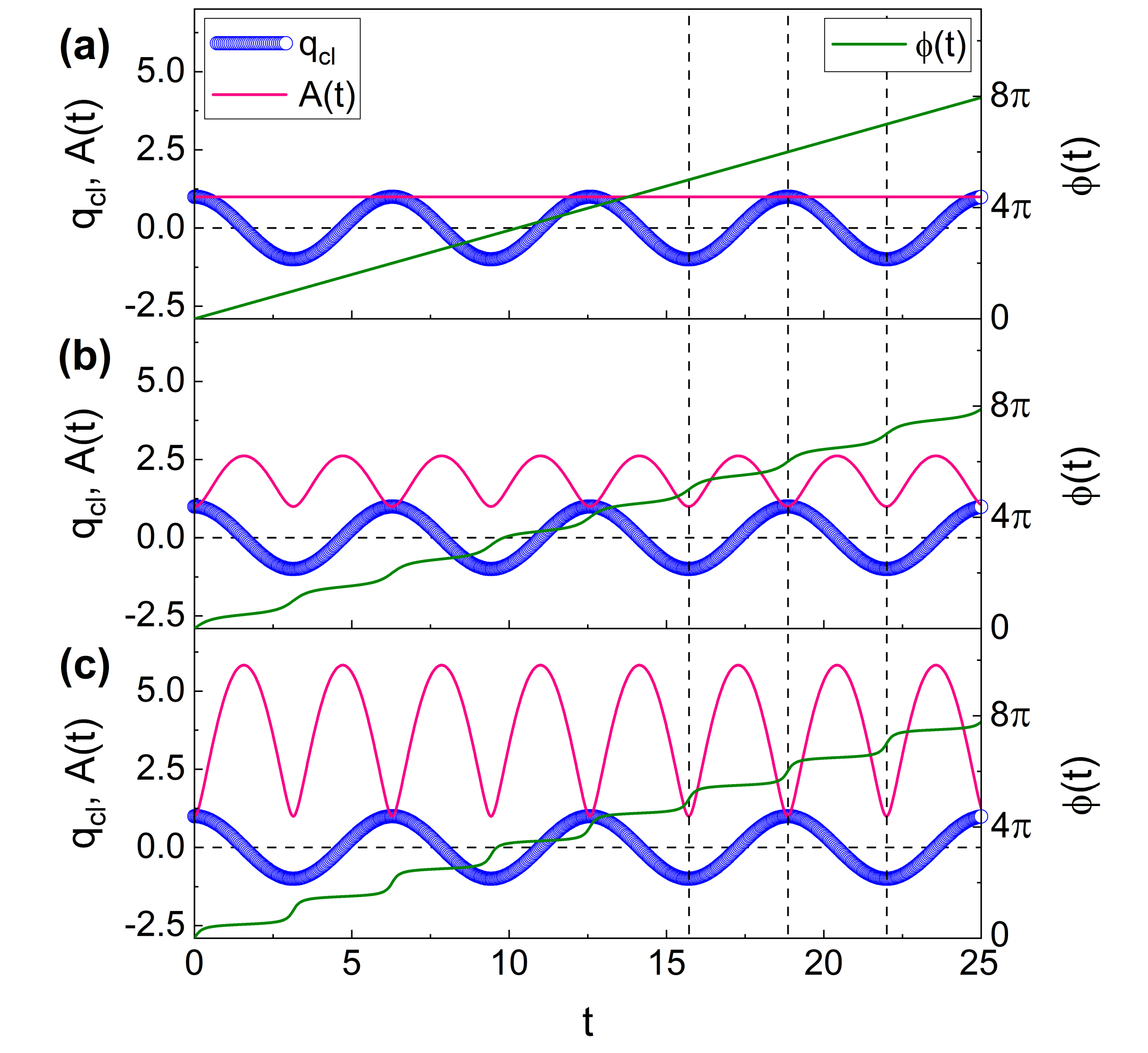}
\caption{\label{Fig1}
Time evolution of the classical trajectory $q_{\rm cl}$ (thick blue line) and the hidden variables $A(t)$ (pink line)
and $\phi(t)$ (olive line) for the harmonic oscillator.
The parameter sets ($f_0$, $\vartheta$, $\theta$, $\phi_0$) 
are (1.0, 0, 0, 0) for (a), (1.5, 0, 0, 0) for (b), and (3.0, $\pi/8$, $\pi/4$, -0.859) for (c).
The value of $Q_0$ is chosen to be 1 for (a), 1.6180 for (b), and 2.4142 for (c). 
These values are determined according to Eq. (\ref{11}) to ensure consistency with the corresponding 
classical solution.
The other parameters are set to $\omega=1$, $m=1$, and $\hbar=1$.
All three panels show the same classical trajectory, while the hidden variables exhibit different time evolutions.
}
\end{figure}

As a quantum state associated with this system, we consider a coherent-state-type solution, since 
coherent states are generally regarded as quantum states that most closely resemble classical motion.
Such a state can be constructed by solving the eigenvalue equation
$
\hat{a} |\alpha \rangle =\alpha |\alpha \rangle. \label{}
$
A straightforward calculation in the position representation yields the normalized eigenfunction as
\be
\langle q |\alpha \rangle = N(t)
\exp \bigg( -\f{\zeta(t)}{2} [ 1-
i X(t) ]q^2 + \sqrt{{2\zeta(t)}} \alpha q \bigg), \label{13}
\ee
where $N(t) = [{\zeta(t)}/{\pi }]^{1/4} \exp [ -(|\alpha|^2+ \alpha^2)/2 ]$,
$\alpha = \alpha_0 e^{-i[\phi(t)+\theta]}$,
and $\alpha_0 = \sqrt{m\omega/(2\hbar)}{Q}_0$.
The wave function, as given in Eq. (\ref{13}), has no classical analog. 
Nevertheless, it plays an essential role in describing the quantum dynamics of the particle. 
On one hand, from the relation for the eigenvalue
$
\alpha = \sqrt{{\zeta}/{2}}\left(1- i X \right) q_{\rm cl}
+ [{i}/({\hbar}\sqrt{2\zeta})] p_{\rm cl}  \label{}
$
and its Hermitian conjugate where $p_{\rm cl} = m d q_{\rm cl}/ d t$,
we conclude that
\be
q_{\rm cl} = \sqrt{\f{2}{\zeta(t)}} \alpha_0\cos[\omega T (t)+\theta].  \label{14}
\ee
This agrees with the formula for the classical solution that we initially defined in this subsection.

\begin{figure}
\centering
\includegraphics[keepaspectratio=true]{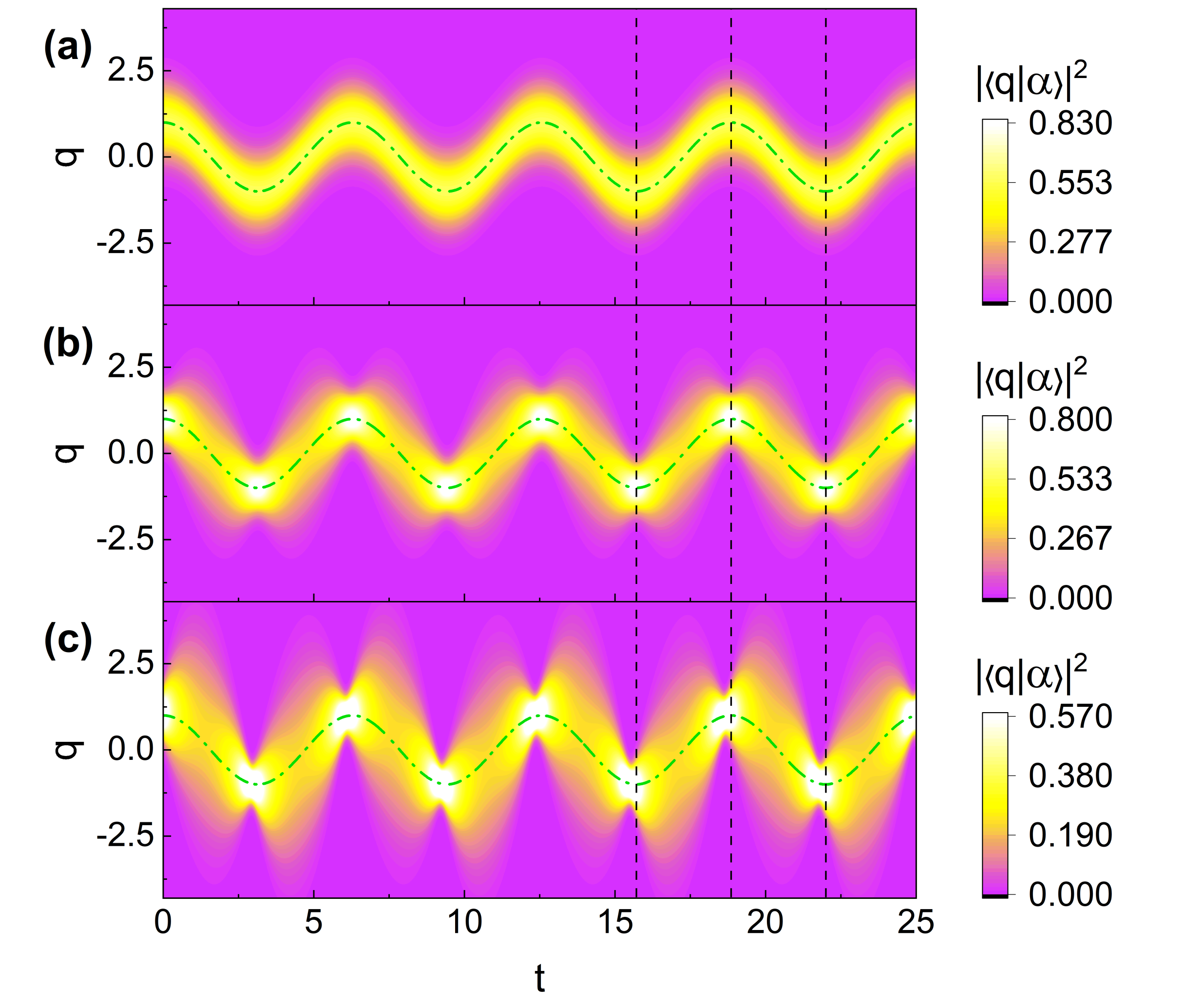}
\caption{\label{Fig2}
Contour plots of $|\langle q |\alpha \rangle|^2$ for the wave function given in Eq. (\ref{13})
for the harmonic oscillator,
where ($f_0$, $\vartheta$, $\theta$, $\phi_0$) are (1.0, 0, 0, 0) for (a), (1.5, 0, 0, 0) for (b), 
and (3.0, $\pi/8$, $\pi/4$, -0.859) for (c)
which are the same as those of Fig. 1.
$Q_0$, as well as the other parameters, is also chosen to be the same as in 
the corresponding panel of Fig. 1.
A reference line (green line) in each panel represents $q_{\rm cl}$ from the corresponding panel of Fig. 1.
A comparison of the three panels reveals the diversity and subtlety of quantum behavior resulting 
from the different time evolutions of the hidden variables, whereas the classical trajectories 
are identical.
}
\end{figure}

We have plotted the classical solutions for several different time-dependent variations of the 
hidden variables ($A(t)$, $\phi(t)$) in Fig. 1,
along with the corresponding quantum-mechanical probability densities, i.e., the absolute squares 
of the quantum wave functions, in Fig. 2.
Figure 1 shows that the classical solutions remain unchanged across the three panels, 
even though the hidden variables ($A(t)$, $\phi(t)$) follow different time evolutions.
That is, $q_{\rm cl}(t)$ follows the same sinusoidal trajectory in all three panels.
In contrast, Fig. 2 shows that the quantum-mechanical probability density, $|\langle q |\alpha \rangle|^2$, 
has a finite width, unlike the classical trajectory.
Although the center of the probability density follows the same trajectory as the classical solution, its 
width varies depending on the time evolution of the hidden variables ($A(t)$, $\phi(t)$).
As the value of $f_0$ that determines the scale of time variation of $A(t)$ increases compared to
unity, which is its reference value, the quantum outcome greatly deviates from its
standard variation given in Fig. 2(a).
In particular, as $A(t)$ instantaneously increases, the probability distribution becomes broader.
These results suggest that different hidden-variable configurations, which cannot be distinguished 
through classical observations, can lead to different quantum-mechanical probability distributions.
Thus, the hidden variables may have observable consequences from a quantum-mechanical perspective.

Although we have chosen $A(t)$ as given by Eq. (\ref{6}) with Eq. (\ref{6+1}), 
and $\phi(t)$ as given by Eq. (\ref{8}), as a particular case for illustrative purposes, 
it may be possible to develop HVTs using various functional forms of ($A(t)$, $\phi(t)$)
that satisfy the constraint imposed by Eq. (\ref{5}).
Furthermore, it is also possible to extend our theory to systems beyond the SHO.
The next subsection focuses on these extensions.
\\
{\bf 3.2. Extending hidden-variable theory to other systems 
} \\
{\it 3.2.1. Free particle} \\
Unlike the harmonic oscillator, a free particle is an unconfined system and thus exhibits fundamentally 
different dynamical behavior. Extending the HVT developed in the preceding section to a free 
particle therefore provides an opportunity 
to examine the applicability of our framework to 
systems with different types of classical motion. 
Similarly to that of the SHO, we consider $q_{\rm cl}$ of the form
\be
q_{\rm cl} = {\mathcal Q}_0 \sqrt{g(t)} \cos[\phi(t)+\theta] , \label{19}
\ee
where $g(t)$ is a time function, 
${\mathcal Q}_0$ is a real constant.
We choose $g(t)$ for this case as
\be
g(t) =  k_1 (1+\varepsilon t)+ k_2 (1-\varepsilon t)+k_3 (1+\varepsilon t)(1-\varepsilon t),  \label{20}
\ee
where $k_1$ and $k_2$ are positive constants that satisfies $k_1k_2 \geq 1$,
$k_3 = \sqrt{k_1k_2-1}-{(k_1+k_2)}/{2}$, and $\varepsilon$ is a positive constant.
Then, $\phi(t)$ is obtained from $\phi(t) = \varepsilon {\mathcal T}(t)$, where ${\mathcal T}(t)$ also satisfies
the similar form as Eq. (\ref{7}) such that ${\mathcal T}(t) = \int^t g^{-1}(t') d t' $.
Hence, further use of Eq. (\ref{20}) leads to
\be
\phi(t) = \tan^{-1} \bigg( \f{1}{2} [k_1(1+\varepsilon t)-k_2(1-\varepsilon t) - 2\sqrt{k_1k_2-1}\varepsilon t] \bigg)+\phi_0. \label{21}
\ee

By using the basic mechanics, we can show that Eq. (\ref{19}) can be rewritten as
\be
q_{\rm cl} = q_0 + v_0 t, \label{15}
\ee
where
\ba
q_0 &=& {\mathcal Q}_0 K \cos \sigma, \label{16} \\
v_0 &=& \f{\varepsilon {\mathcal Q}_0}{2 K} [ (k_1-k_2)\cos \sigma - 2 \sin \sigma ], \label{17}
\ea
with $K = [(k_1+k_2)/2 + \sqrt{k_1k_2-1}]^{1/2}$ and $\sigma = \tan^{-1}[(k_1-k_2)/2]+\phi_0+\theta$.
Hence the particle that is described by Eq. (\ref{19}) undergoes free motion with initial position and speed as
Eqs. (\ref{16}) and (\ref{17}) respectively.
Obviously, the particle satisfies the classical
equation of motion for the free particle:
$
{d^2 q_{\rm cl}}/{dt^2} = 0.  \label{22}
$

\begin{figure}
\centering
\includegraphics[keepaspectratio=true]{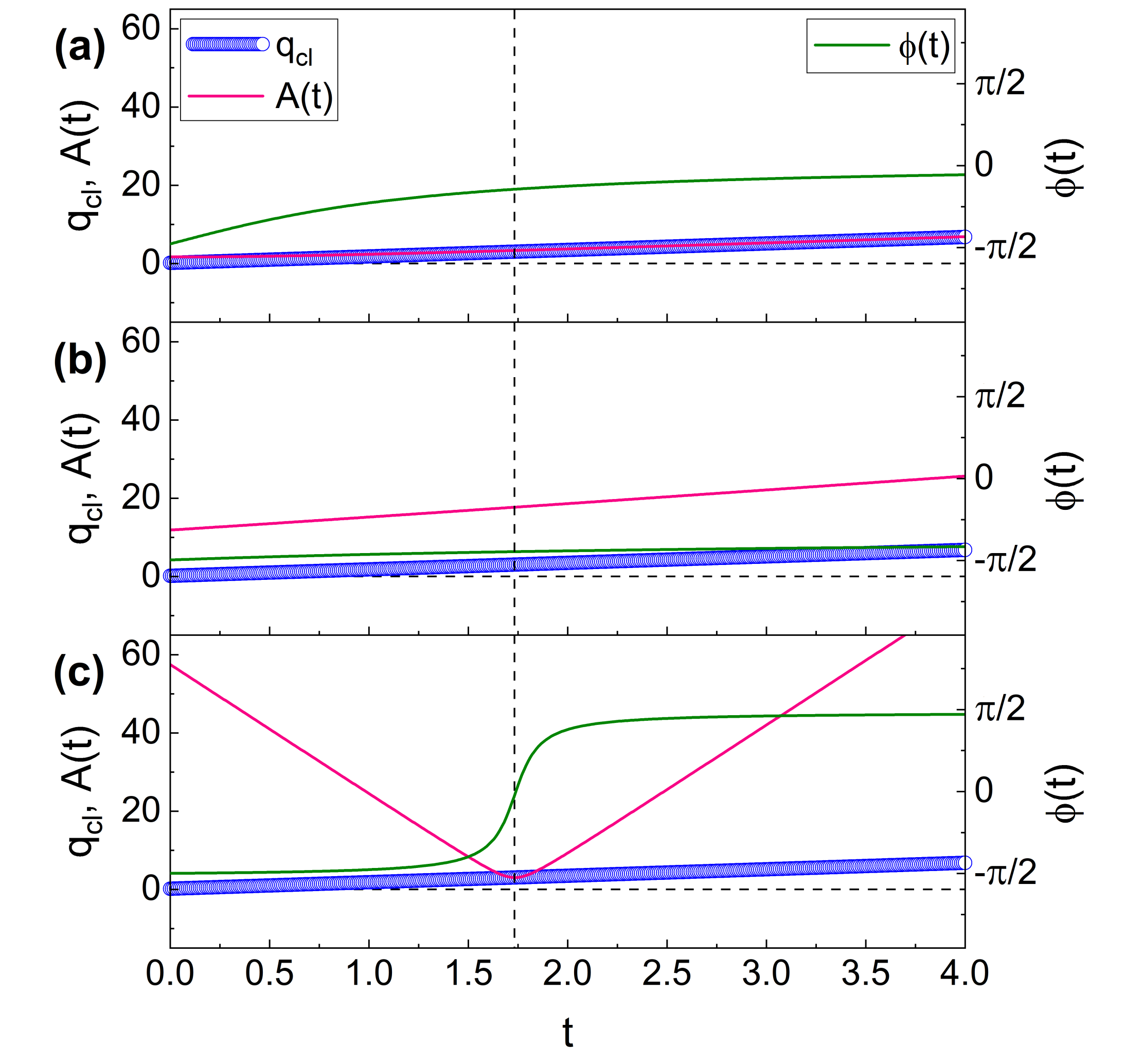}
\caption{\label{Fig3}
Time behavior of $q_{\rm cl}$ (thick blue line) and hidden variables $A(t)$ (pink line)
and $\phi(t)$ (olive line) for a free particle,
where (${\mathcal Q}_0$, $k_1$, $k_2$, $\phi_0$) are (1.66, 1, 1, -1.5) for (a), (4.38, 6, 2, -2.667)
for (b),
and (10.0, 3, 41, -0.05) for (c).
$A(t)$ is defined by $A(t)={\mathcal Q}_0 \sqrt{g(t)}$ in this case.
Other parameters that we used are $\varepsilon=1$, $m=1$, $\hbar=1$, and $\theta=0$.
While the evolution of $q_{\rm cl}$ is drawn using Eq. (\ref{19}),
we see that the evolution is identical to 
Eq. (\ref{15}) with $q_0 = 0.1$ and $v_0 = 1.65$
for all three panels.
Despite the same classical trajectory, the hidden variables evolve differently in each panel.
}
\end{figure}

Let us now turn our attention to quantum result.
We define an annihilation operator as
$
\hat{b}= \sqrt{{\xi}/{2}}\left(1- i Y \right) \hat{q}
+ [{i}/({\hbar}\sqrt{2\xi})] \hat{p},  \label{}
$
where
$\xi = {m \varepsilon}/[\hbar g(t)]$ and $Y = {\dot{g}(t)}/({2 \varepsilon})$.
This operator and its Hermitian conjugate also satisfy the commutation $[\hat{b}, \hat{b}^\dagger]=1$.
The eigenvalue equation of the annihilation operator can be written in the form
$
\hat{b} |\beta \rangle =\beta |\beta \rangle. \label{}
$
Then, from the procedure similar to that of the harmonic oscillator,
the quantum wave function for the free particle is given by
\be
\langle q |\beta \rangle = {\mathcal N}(t)
\exp \bigg( -\f{\xi(t)}{2} [ 1-
i Y(t) ]q^2 + \sqrt{{2\xi(t)}} \beta q \bigg), \label{23}
\ee
where ${\mathcal N}(t) = [{\xi(t)}/{\pi }]^{1/4} \exp [ -(|\beta|^2+ \beta^2)/2 ]$.
On the other hand, the eigenvalue can be expressed as
\be
\beta = \beta_0 e^{-i[\phi(t)+\theta]},  \label{24}
\ee
where $\beta_0 = \sqrt{m \varepsilon/(2\hbar)}{\mathcal Q}_0$.
The state represented in Eq. (\ref{23}) is the coherent state of the free particle.

\begin{figure}
\centering
\includegraphics[keepaspectratio=true]{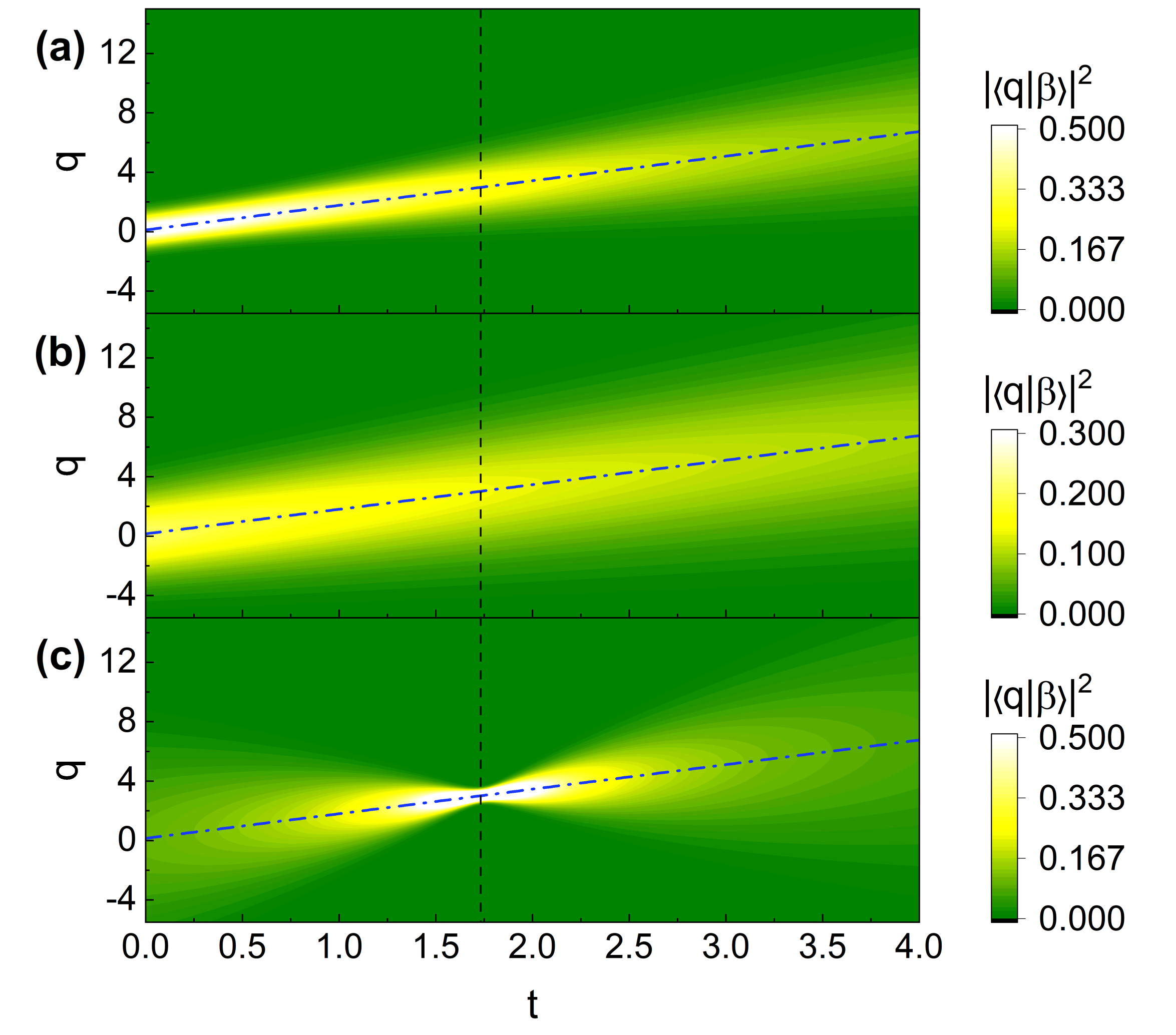}
\caption{\label{Fig4}
Contour plots of $|\langle q |\beta \rangle|^2$ for the wave function given in Eq. (\ref{23})
for a free particle,
where (${\mathcal Q}_0$, $k_1$, $k_2$, $\phi_0$) are (1.66, 1, 1, -1.5) for (a), (4.38, 6, 2, -2.667) for (b),
and (10.0, 3, 41, -0.05) for (c), corresponding to the same parameter sets as those used in Fig. 3.
The other parameters used are also identical to those of Fig. 3.
A reference line (blue line) in each panel is $q_{\rm cl}$ given in the corresponding panel of Fig. 3.
Analyzing the evolution of the wave packets in each panel in light of the corresponding hidden-variable 
information in Fig. 3 reveals that distinct quantum behaviors emerge, while the classical 
trajectories in all three panels are identical.
}
\end{figure}

We have plotted the time evolution of the classical solution $q_{\rm cl}$ and the corresponding
hidden variables in Fig. 3, whereas the corresponding quantum results are
provided in Fig. 4.
This quantum result also different from each other depending on the variables ($A(t)$, $\phi(t)$),
while the classical solutions are indistinguishable.
In particular, the wave packet in Fig. 4(c) gradually becomes narrower at first and then
it becomes broaden as usual as time progresses.
This behavior illustrates how the time-dependent amplitude and phase jointly determine the evolution 
of the quantum wave packet.

These results further suggest that different choices of hidden variables, although indistinguishable 
at the classical level, may lead to different quantum-mechanical descriptions. This observation 
supports the possibility of extending the framework  proposed for the SHO 
to the free particle.
\\
{\it 3.2.2. Inverted oscillator} \\
We now extend the hidden-variable framework to an inverted harmonic oscillator. 
In contrast to the harmonic oscillator, the inverted oscillator exhibits unstable classical dynamics, 
with trajectories that generally grow exponentially with time. The classical equation of motion is 
given by
\be
\ddot{q} - \varpi^2 q= 0 , \label{i29}
\ee
where $\varpi$ is a positive constant.
Its general solution can be expressed as
\be
q_{\rm cl} = A_{\rm c}\cosh(\varpi t)+ A_{\rm s}\sinh(\varpi t),  \label{i30}
\ee
where $A_{\rm c}$ and $A_{\rm s}$ are arbitrary real constants determined by the initial conditions.

To construct the hidden-variable representation, we introduce a time function of the form
\be
h(t) = k_1\sinh^2(\varpi t+\vartheta)
+k_2\cosh^2(\varpi t+\vartheta)
+k_3 \sinh [2(\varpi t+\vartheta)], \label{i31}
\ee
where $k_1$, $k_2$, and $k_3$ are real constants satisfying $k_1>0$, $k_2>0$, $k_1k_2 \geq 1$, and
$
k_1k_2-k_3^2=1. \label{}
$
Then, it is possible to establish a hidden phase variable as $\phi(t)=\varpi {\textsf T}(t)$
where
$
{\textsf T}(t) = \int^t h^{-1}(t')dt'. \label{}
$
The integral can be evaluated analytically, yielding 
\be
{\textsf T}(t) = \f{1}{\varpi}\tan^{-1} [ k_3+k_1\tanh(\varpi t +\vartheta) ] +{\textsf T}_0, \label{i32} \\
\ee
where ${\textsf T}_0$ is a constant.

Then, the classical solution is of the form
\be
q_{\rm cl} = A(t)\cos[\varpi {\textsf T}(t)+\theta],  \label{i35}
\ee
where $A(t) = \sqrt{{2}/{\chi(t)}} \gamma_0$ with $\chi = {m\varpi}/[\hbar h(t)]$.
It can be verified that this expression satisfies Eq. (\ref{i29}) 
and hence equivalent to Eq. (\ref{i30}).
Consequently, the time-dependent amplitude and phase provide an alternative representation 
of the standard solution in Eq. (\ref{i30}). 
Different choices of the parameters $k_1$, $k_2$, and $\vartheta$ can therefore describe the same 
classical trajectory through different hidden-variable representations.

We now turn to the quantum description. Following the procedure used for the SHO and 
the free particle, we introduce a time-dependent annihilation operator,
$
\hat{c}= \sqrt{{\chi}/{2}} (1 - i Z) \hat{q}
+{ i}\hat{p}/{(\hbar\sqrt{2\chi })}  
  \label{}
$
where $Z = {\dot{h}(t)}/{(2 \varpi )}$.
Using the canonical commutation relation $[\hat{q},\hat{\hat{p}}]=i\hbar$, 
we obtain $[\hat{c},\hat{c}^\dagger]=1$.

\begin{figure}
\centering
\includegraphics[keepaspectratio=true]{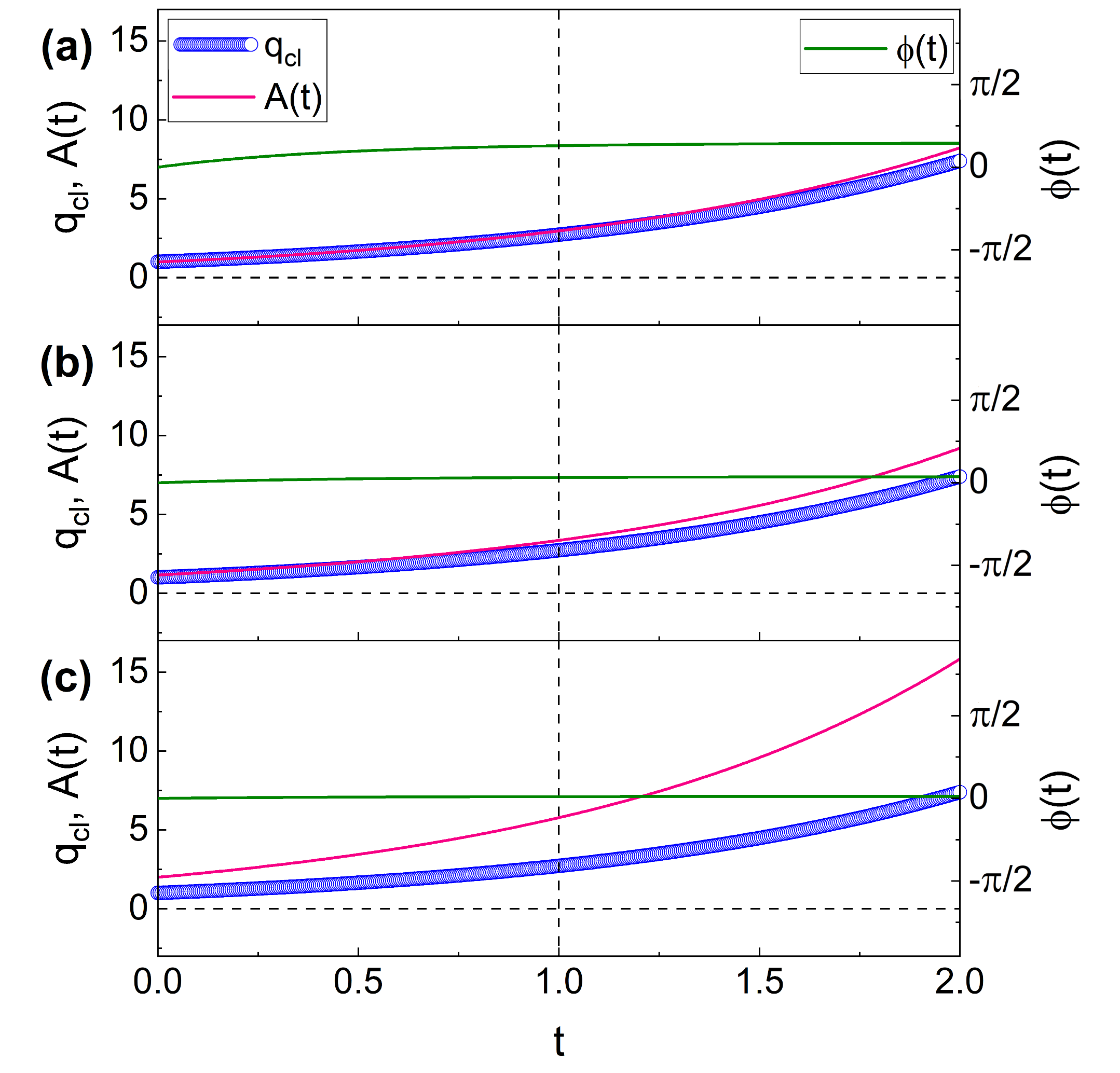}
\caption{\label{Fig5}
Time behavior of $q_{\rm cl}$ (thick blue line) and hidden variables $A(t)$ (pink line)
and $\phi(t)$ (olive line) for the inverted oscillator,
where (${\textsf Q}_0$, $k_1$, $k_2$, $\theta$, ${\textsf T}_0$) are (1, 2, 1, 0, -0.7854) for (a), 
(0.577351, 5.488, 4, $\pi$/6, -1.3557)
for (b), and (0.577344, 15.798, 12, $\pi$/3, -1.4981) for (c).
Among the two possible values of $k_3$, which are $k_3=\pm \sqrt{k_1k_2 –1}$, we have chosen the positive sign.
Other parameters used are $\varpi=1$, $\vartheta=0$, $m=1$, and $\hbar=1$.
The evolution of $q_{\rm cl}$ is drawn using Eq. (\ref{i35}),
but it is identical to that given by Eq. (\ref{i30}) with the choice of $A_{\rm c} =A_{\rm s}=1$
for all three panels.
Although the classical trajectory is the same, the hidden variables exhibit distinct time evolutions.
}
\end{figure}

We consider the eigenvalue equation
$
\hat{c} |\gamma \rangle =\gamma |\gamma \rangle. \label{}
$
In the position representation, its solution, corresponding to a coherent state, is given by
\be
\langle q |\gamma \rangle = {\textsf N}(t)
\exp \bigg( -\f{\chi(t)}{2} [ 1-
i Z(t) ]q^2 + \sqrt{{2\chi(t)}} \gamma q \bigg), \label{i34}
\ee
where ${\textsf N}(t) = [{\chi(t)}/{\pi }]^{1/4} \exp [ -(|\gamma|^2+ \gamma^2)/2 ]$.
The corresponding eigenvalue is expressed as $\gamma = \gamma_0 e^{-i[\phi(t)+\theta]}$,
where $\gamma_0 = \sqrt{m\varpi/(2\hbar)}{\textsf Q}_0$, and ${\textsf Q}_0$ 
is a scale parameter characterizing the amplitude of the classical trajectory.
The width of the state in Eq. (\ref{i34}) is time-dependent and determined by $\chi(t)$, 
which is itself defined in terms of $h(t)$. 
Thus, the function $h(t)$, which governs the amplitude of the classical hidden-variable 
representation, also controls the width of the quantum state. This result establishes 
a direct connection between the hidden-variable description of the classical trajectory 
and the time evolution of the quantum wave packet.

We illustrate these results in Figs. 5 and 6. Figure 5 shows the classical trajectories and 
the corresponding hidden-variable amplitudes and phases for different choices of the 
parameters in Eq. (\ref{i31}). Although the individual hidden-variable representations differ, 
they reproduce the same classical trajectory. In particular, the relative amplitude of 
the hidden-variable function increases from Fig. 5(a) to Fig. 5(c).

\begin{figure}
\centering
\includegraphics[keepaspectratio=true]{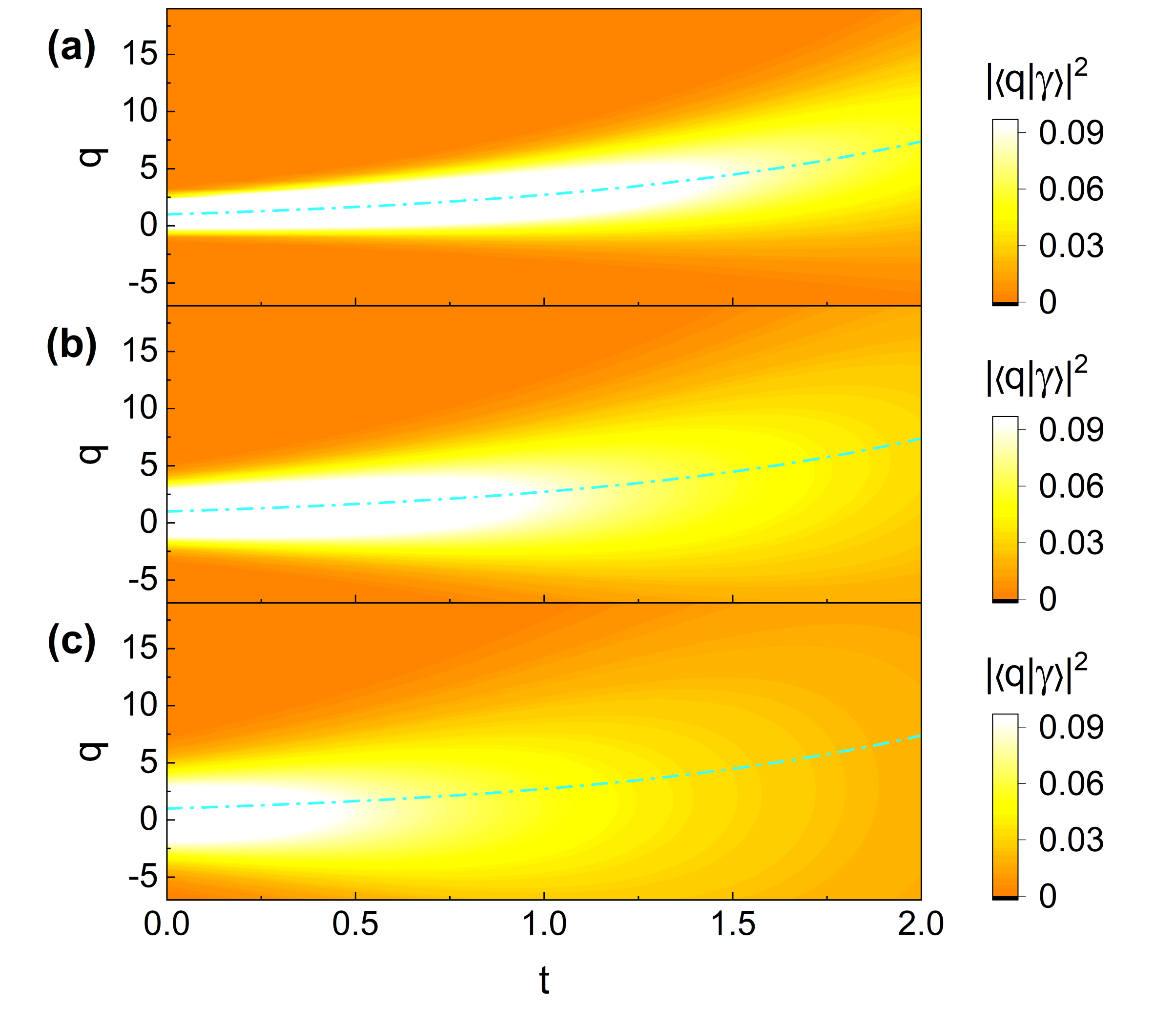}
\caption{\label{Fig6}
Contour plots of $|\langle q |\gamma \rangle|^2$ for the wave function given in Eq. (\ref{i34})
for the inverted oscillator,
where (${\textsf Q}_0$, $k_1$, $k_2$, $\theta$, ${\textsf T}_0$) are (1, 2, 1, 0, -0.7854) for (a), 
(0.577351, 5.488, 4, $\pi$/6, -1.3557)
for (b), and (0.577344, 15.798, 12, $\pi$/3, -1.4981) for (c), corresponding to the same 
parameter sets as those used in Fig. 5.
The other parameters used are also identical to those of Fig. 5, 
with $k_3$ chosen in the same manner as in Fig. 5.
A reference line (cyan line) in each panel represents $q_{\rm cl}$ corresponding to the 
respective panel in Fig. 5.
Comparing the wave evolutions across the three panels highlights the significant role of hidden 
variables in the quantum dynamics of the inverted oscillator.
}
\end{figure}

The corresponding quantum probability distributions are presented in Fig. 6. By comparing 
the different panels, we observe that the width of the wave packet increases with 
the amplitude of the corresponding hidden-variable function. This behavior reflects the diversity
in the evolution of the wave packet depending on $h(t)$. 
Therefore, although the classical trajectories are identical, the associated quantum 
states exhibit distinguishable spatial distributions.

These results demonstrate that the hidden-variable framework can also be extended to an 
inverted oscillator. More importantly, they show that different hidden-variable representations, 
which are indistinguishable at the classical level, can be associated with different 
descriptions in probability density at the quantum level. The inverted oscillator thus provides 
another example illustrating the role of the hidden variables in determining the quantum-state 
representation associated with a given classical trajectory.
\\
\\
{\bf 3.3. The role of hidden phase variables in quantum-state evolution} \\
So far, we have introduced a time-dependent hidden phase variable for each of the three systems 
considered in this work. 
Specifically, it is given by $\phi(t) = \omega T(t)$ for the
harmonic oscillator,  $\phi(t) = \varepsilon {\mathcal T}(t)$ for the free particle, and  
$\phi(t) = \varpi {\textsf T}(t)$ for the inverted oscillator.
Although these systems exhibit different types of classical dynamics, their quantum states can 
be described within a common coherent-state framework.

In particular, the corresponding wave functions can be expressed in a unified form as  
\be
\psi(q,t) = \langle q | u(t) \rangle e^{-i[\phi(t)+\theta]/2} , \label{w34}
\ee
where $| u(t) \rangle$ represents the time-dependent quantum state. It corresponds to
$| \alpha(t) \rangle$, $| \beta(t) \rangle$, and $| \gamma(t) \rangle$ for the harmonic oscillator, 
free particle, and inverted oscillator, respectively.
With this additional phase factor, the resulting wave function satisfies the corresponding 
time-dependent Schrödinger equation for each system.
Thus, the phase factor, which incorporates the hidden phase, is essential for 
a complete quantum description of the system's time evolution.
This common mathematical structure establishes a connection between the hidden-variable 
representation of classical trajectories and the corresponding quantum dynamics.
In this sense, the hidden phase variable plays a role beyond merely specifying the phase 
of the classical trajectory, as it also contributes to the complete quantum wave function.
This provides a deeper understanding of the superposition phenomena arising from the hidden 
phase of quantum states and may thus be instrumental in characterizing a broader range of 
associated quantum effects, including nonclassical behavior.

While the hidden amplitude and phase are intrinsically connected, 
the hidden phase governs the interference properties of quantum states, whereas the hidden amplitude 
determines their probability distributions.
Although a global phase does not affect the probability density of an isolated 
quantum state, the relative phase between two states or between different components of a 
superposition can directly influence observable interference patterns. Consequently, 
differences in the hidden phase factors associated with the individual states can contribute 
to observable quantum effects when these states interfere in a superposition.

Interactions between a quantum system and its environment can modify the relative 
phases and coherence of quantum states, thereby affecting their interference properties.
The resulting loss of quantum coherence suppresses interference and is associated with 
fundamental phenomena such as decoherence and the emergence of classical behavior \cite{idc1,idc2,idc3}.
Such phenomena may be explored in terms of the coupled evolution of the 
hidden phase and amplitude, potentially providing further insight into the relationship between 
quantum interference and the transition to classicality.
\\
\\
{\bf 4. Conclusion \vspace{0.2cm}}
\\
Based on our hidden-variable framework, we have investigated how two variables—the amplitude and the 
phase—influence the quantum behavior of a system without altering its classical solution. 
We first developed the formalism for the harmonic oscillator and then extended it to a free 
particle and an inverted oscillator, showing that the framework can accommodate systems 
with distinct classical dynamical behaviors.
In all three cases, different pairs of time-dependent amplitude and phase functions were constructed, 
whose combinations reproduce the same classical solution despite their individual temporal
evolutions.
At the quantum level, however, these different hidden-variable representations lead to distinct 
quantum-state evolutions: the hidden amplitude determines the spatial width of the wave packet, 
whereas the hidden phase can influence interference patterns arising from the 
superposition of quantum states.

The choice of hidden-variable representation 
therefore plays a crucial role in determining the
quantum behavior associated with a given classical trajectory, 
revealing features that 
cannot be inferred from the classical trajectory.
In particular, 
the wave packets can exhibit different temporal behaviors, including expansion, contraction, and spreading, 
depending on the evolution of the hidden variables. 
This demonstrates how the 
hidden-variable structure provides additional information about quantum-state evolution 
beyond the classical equations of motion.

The present framework may provide insight into the role of hidden variables 
in the diversity of quantum evolution, particularly in connection with nonclassical 
quantum properties \cite{fqi1,fqi2,nhv}.
Extending the formulation to more general quantum systems and states, including those governed 
by explicitly time-dependent Hamiltonians, may open new avenues for investigating hidden-variable 
mechanisms and their implications for quantum dynamics.
\\


\end{document}